\documentclass[conference]{IEEEtran}
\IEEEoverridecommandlockouts

\usepackage{booktabs} 
\usepackage{multirow}
\usepackage{cite}
\usepackage{amsmath,amssymb,amsfonts}
\usepackage{bm}
\usepackage{hyperref}
\usepackage{graphicx}
\usepackage{textcomp}
\usepackage{xcolor}
\usepackage{algpseudocode}
\usepackage[switch]{lineno}
\ifCLASSOPTIONcompsoc

\usepackage[caption=false,font=normalsize,labelfont=sf,textfont=sf]{subfig}
\else
 \usepackage[caption=false,font=footnotesize]{subfig}
\fi

\def\BibTeX{{\rm B\kern-.05em{\sc i\kern-.025em b}\kern-.08em
    T\kern-.1667em\lower.7ex\hbox{E}\kern-.125emX}}
\begin{document}

\title{Joint Optimization of MEC Offloading\\ and Traffic Signal Control via Diffusion-based Hierarchical DRL
}

\author{Rui~Wang$^{\dag}$, Tong~Li$^{\dag}$, Zhu~Xiao$^{\dag}$, Shiceng~Zhang$^{\S \mathparagraph}$, Zhuo~Tang$^{\dag}$, Kenli~Li$^{\dag}$\\
$^{\dag}$College of Computer Science and Electronic Engineering, Hunan University, Changsha, China.
\\$^{\S}$ Xidian University, Xian, China. \\
$^{\mathparagraph}$ The 54th Research of CETC, Shijiazhuang, China. \\
E-mail: tliay@hnu.edu.cn

\thanks{Tong Li is the corresponding author.}
\thanks{This work was supported in part by the National Natural Science Foundation of China under Grant U24A20247 and Grant 62471277, in part by the Young Elite Scientists Sponsorship Program by CAST under Grant ZB2025-293, in part by the Fundamental Research Funds for the Central Universities under Grant 531119200354.}

}


\IEEEoverridecommandlockouts
\IEEEpubid{\makebox[\columnwidth]{979-8-3195-1703-6/26/\$31.00~\copyright2026 IEEE \hfill}
\hspace{\columnsep}\makebox[\columnwidth]{ }}

\maketitle


\IEEEpubidadjcol

\begin{abstract}
The rapid proliferation of vehicular applications has intensified the demand for Mobile Edge Computing (MEC). Existing resource management strategies typically treat Traffic Signal Control (TSC) as a static environmental constraint, ignoring the coupling effect between vehicles' mobility and computational power. In this paper, we propose {J}oint {O}ptimization via {D}iffusion-based {H}ierarchical {D}RL ({JO-DHD}) to synergize active traffic regulation with task offloading. Specifically, we design a hierarchical control mechanism in which the high-level agent manipulates traffic signals to form ad hoc vehicular computing clusters during high-load periods, thereby converting temporary vehicle aggregation into usable computational capacity. To address the resulting high-dimensional hybrid action space, we introduce a conditional diffusion-based actor that uses a conditional diffusion process for policy generation. Extensive experiments show that JO-DHD outperforms state-of-the-art baselines by 9.8\% in composite performance, achieving an optimal trade-off between mobility efficiency and computational latency.
\end{abstract}


\section{Introduction}\label{sec:Introduction}
The exponential rise in computational demand, driven by resource-intensive applications such as autonomous driving, Large Language Models (LLMs), and augmented reality, has placed unprecedented pressure on Mobile Edge Computing (MEC) infrastructure~\cite{jiang2025collaborative, xu2021edge}. Thus, MEC offloading has been developed to redistribute workloads and optimize resource utilization \cite{qin2023joint, 11398367}. These frameworks orchestrate network resources by offloading tasks from Roadside Units (RSUs) to nearby vehicles, balancing completion latency against available vehicular computing power. However, high-speed mobility remains a critical bottleneck; vehicles' rapid movement across RSU coverage zones leads to unstable transmissions, excessive handover overhead, and potential data loss.

\begin{figure}[tb] 
\centering
\vspace{-2mm}
\includegraphics[width = \linewidth]{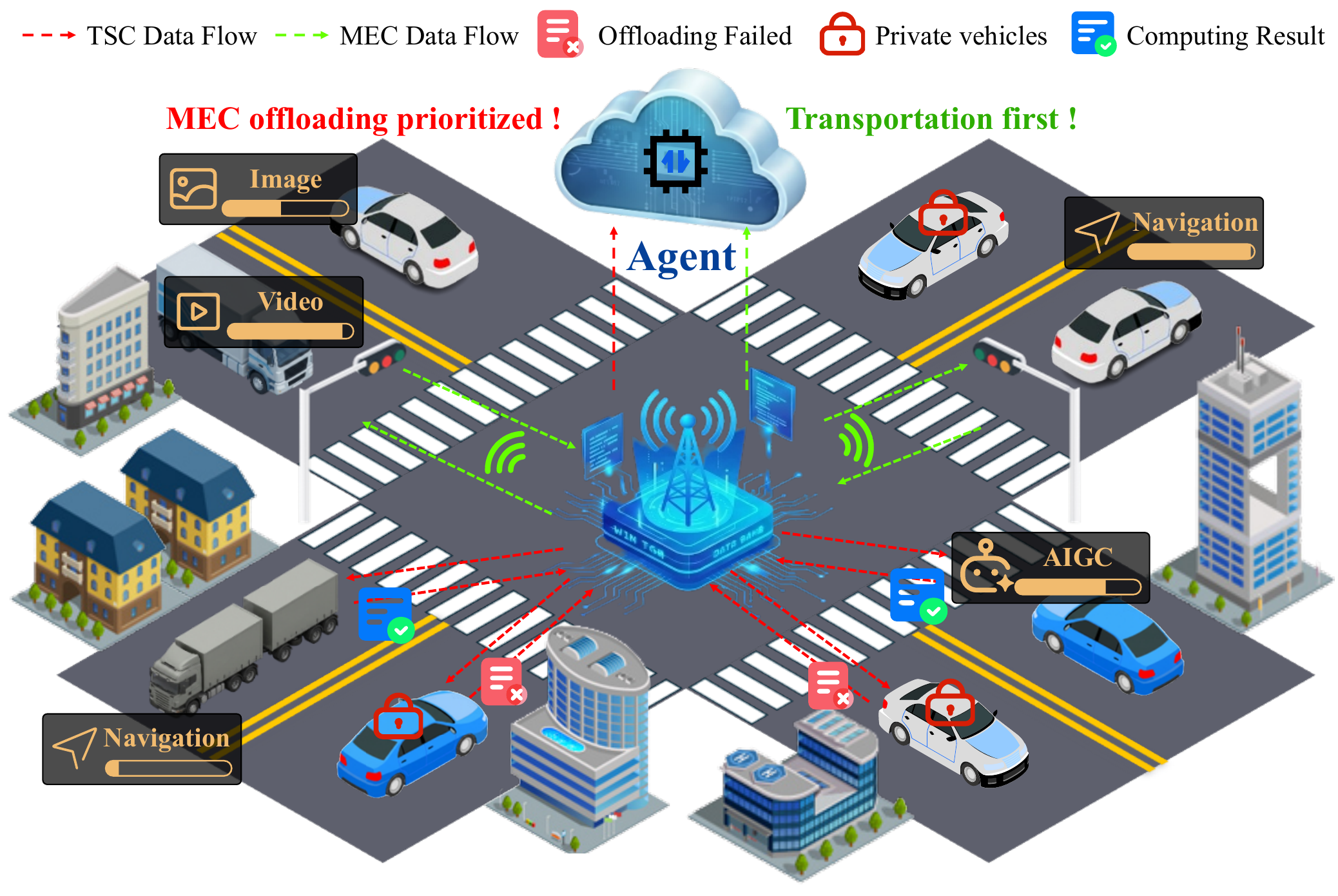}
\vspace{-5mm}
\caption{Illustration of the joint TSC and MEC offloading optimization scenario. The central agent orchestrates the complex interplay between physical traffic flows (red dashed lines) and cyber data streams (green dashed lines). By dynamically modulating signal phases, the system acts as a strategic arbiter: it either prioritizes MEC offloading by retaining vehicles to cultivate localized computation clusters or switches to a transportation-first mode to maximize mobility efficiency, thereby converting idle onboard resources into a usable edge computing reservoir.}
\label{fig:scenario}
\vspace{-5mm}
\end{figure} 

To address these challenges, we propose jointly optimizing Traffic Signal Control (TSC) and MEC offloading. 
Fig.~\ref{fig:scenario} depicts such a scenario, where the agent coordinates the interplay between physical traffic flows and cyber data streams.
In such urban environments, TSC serves functions beyond traffic-flow management~\cite{11077754, karbasi2025joint}; it can also modulate vehicle dwell times at intersections, thereby cultivating stable, localized 'computation clusters'. For instance, by strategically adjusting signal phases, TSC can induce vehicle aggregation, turning idle onboard resources into a dynamic, high-capacity reservoir for processing delay-sensitive tasks. By unlocking this flexible trade-off between mobility efficiency and computing capacity, this integrated approach provides a robust foundation for next-generation mobile edge computing systems.

Despite the potential for resource pooling, this approach faces two critical challenges: \textit{i)}~\textbf{Conflicting Optimization Objectives:} A fundamental contradiction exists between physical mobility and computational reliability. Maximizing computational utility and ensuring high QoS for delay-sensitive tasks often requires retaining vehicles at intersections to form stable, ad hoc computing clusters. However, such retention directly conflicts with the requirement for vehicle mobility efficiency. A simple weighted sum of these objectives often fails to capture this dynamic trade-off, resulting in a performance bottleneck where optimizing for resource availability inevitably compromises the temporal reliability of offloaded tasks. \textit{ii)}~\textbf{High-Dimensional Hybrid Action Space:} Coordinating discrete traffic signal phases alongside granular offloading decisions for numerous vehicles creates a combinatorial explosion in the action space. Traditional optimization algorithms are often overwhelmed by this dimensionality, hindering efficient exploration of the policy space. Consequently, standard policies often fail to converge to a global optimum, instead collapsing into suboptimal modes due to their inability to effectively navigate the vast, complex decision landscape inherent in large-scale vehicular networks.

In this paper, we propose the joint optimization of MEC offloading and traffic
control via diffusion-based hierarchical DRL, named JO-DHD, which comprises two primary components: a heterogeneous joint optimization mechanism and a diffusion-based DRL network. To resolve the inherent conflict between traffic efficiency and computational utility, the heterogeneous joint optimization mechanism serves as the central controller. This framework integrates the distinct physical dynamics of traffic flow and computational queuing into a unified environment. By formulating a composite reward mechanism, the system dynamically arbitrates between the opposing objectives of minimizing congestion and maximizing task throughput. This synergy enables an adaptive trade-off between `flushing’ vehicles to ensure mobility and retaining them to construct ad hoc computing clusters. Within the diffusion-based DRL network, a conditional diffusion model tackles the combinatorial complexity of high-dimensional hybrid action spaces. Using encoded state features as conditioning inputs, the actor network generates precise joint control actions by progressively refining Gaussian noise via a reverse-denoising Markov chain. This generative paradigm allows the agent to effectively explore the multimodal distribution of optimal strategies, preventing the policy collapse frequently observed in conventional deterministic algorithms.

Our primary contributions are summarized as follows:

$\bullet$ We investigate the joint optimization of TSC and MEC offloading. To the best of our knowledge, this work represents the first attempt to integrate these two distinct domains into a unified framework to explore their coupling effects. This approach bridges the gap between physical mobility and digital computation, enabling a synergy in which traffic flow regulation actively supports computational resource allocation.

$\bullet$ We propose JO-DHD, a diffusion-based hierarchical DRL framework for joint optimization. JO-DHD employs a heterogeneous optimization mechanism to balance the stochastic conflicts between transportation efficiency and computational queuing. Furthermore, the framework utilizes a conditional diffusion actor to capture intricate, multimodal relationships within high-dimensional hybrid action spaces. This generative approach ensures that control policies remain contextually relevant while accurately reflecting the optimal trade-off between mobility and computation.

$\bullet$ We conduct extensive evaluations using a high-fidelity integrated simulation environment. Experimental results demonstrate that JO-DHD significantly outperforms state-of-the-art baselines, achieving a 9.8\% improvement in the composite performance metric (accounting for both vehicle delay and task latency). Moreover, the framework exhibits superior adaptability to dynamic traffic patterns and fluctuating computational loads, validating its robustness in complex urban scenarios.

\section{Preliminaries} 
\label{sec:Preliminaries}

\begin{figure}[tb] 
\centering
\vspace{-2mm}
\includegraphics[width = 0.92\linewidth]{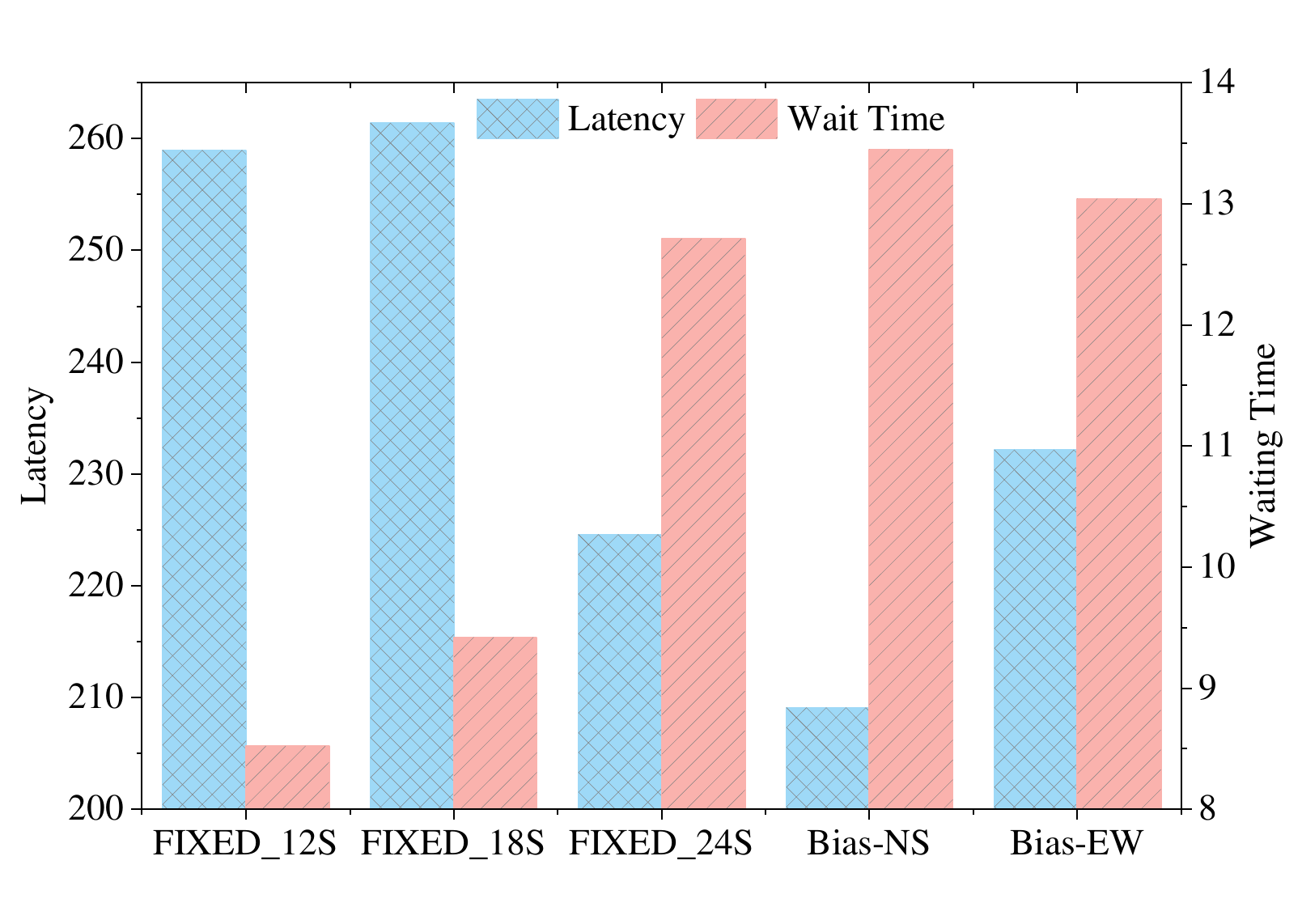}
\vspace{-5mm}
\caption{Impact of five distinct TSC strategies on the trade-off between MEC offloading latency and vehicle waiting time. The significant performance volatility across different fixed and biased presets (e.g., high latency in FIXED\underline{ }12S vs. high congestion in Bias-NS) underscores the necessity for an adaptive framework that can dynamically balance these coupled metrics.}
\label{fig:preliminary}
\vspace{-5mm}
\end{figure} 

In this section, we provide the theoretical background and motivate the necessity of our proposed framework. We discuss the coupling effect between TSC and MEC and the fundamentals of Reinforcement Learning (RL).

\subsection{TSC Impact on MEC Offloading} 
To empirically demonstrate the coupling effect of TSC on MEC, we conducted a preliminary experiment using the greedy offloading algorithm under five distinct signal presets, as shown in Fig.~\ref{fig:preliminary}.
Specifically, we configured three fixed-timing strategies (FIXED\underline{ }12S, FIXED\underline{ }18S, FIXED\underline{ }24S) with phase switching intervals of 12s, 18s, and 24s, respectively, alongside two directional-bias strategies (Bias-NS, Bias-EW) that allocate asymmetric green light durations (i.e., 24s for the priority direction and 12s for the secondary) to favor North-South or East-West flows. 
The results reveal a significant performance trade-off between transportation efficiency and computational reliability: while FIXED\underline{ }12S minimizes vehicle waiting time by rapidly clearing traffic, it incurs high offloading latency due to insufficient dwell time for stable connectivity; conversely, Bias-NS yields the lowest latency by retaining vehicles to form stable computing clusters, yet this comes at the cost of the highest traffic delays. Such drastic volatility confirms that static or simple rule-based TSC fails to balance these conflicting objectives, thereby necessitating a dynamic joint optimization approach.

\subsection{Reinforcement Learning}
RL provides a robust mathematical framework for solving sequential decision-making problems modeled as Markov Decision Processes (MDPs)~\cite{11269671, huang2023safe}. In the context of joint TSC and MEC optimization, the system operates within a stochastic environment characterized by dynamic traffic flows and fluctuating computation loads. Formally defined by the tuple $\langle \mathcal{S}, \mathcal{A}, \mathcal{P}, \mathcal{R}, \gamma \rangle$, the agent observes a state $s_t \in \mathcal{S}$ at each discrete time step, executes a joint action $a_t \in \mathcal{A}$ encompassing signal phase adjustments and task offloading decisions, and receives a scalar reward $r_t$. The core objective is to learn an optimal policy $\pi(a_t|s_t)$ that maximizes the expected cumulative discounted reward. Modern deep RL algorithms, such as Proximal Policy Optimization (PPO) or Soft Actor-Critic (SAC)~\cite{haarnoja2018soft}, leverage neural networks to approximate these policies, enabling effective handling of the high-dimensional, continuous state-action spaces inherent to complex vehicular networks.

\begin{figure}[tb] 
\centering
\vspace{-2mm}
\includegraphics[width = 0.66\linewidth]{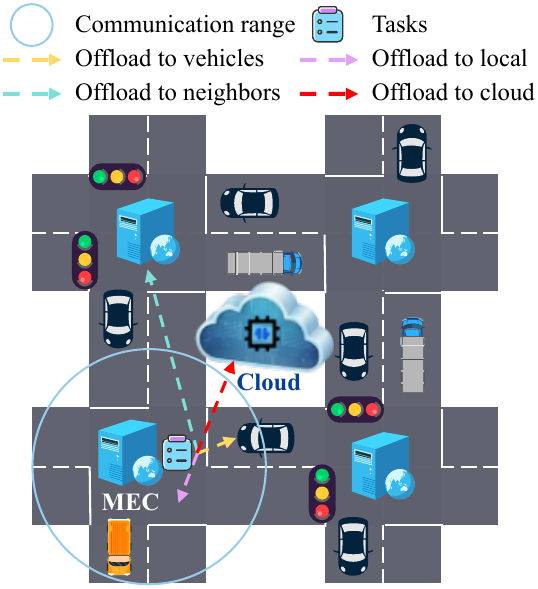}
\caption{Illustration of the proposed hierarchical MEC system model deployed in a multi-intersection urban grid. Each intersection is equipped with an MEC server to coordinate traffic signals and computing tasks. The framework supports dynamic workload distribution among local servers, neighboring intersections, idle vehicles, and the remote cloud to balance computational loads under varying traffic conditions.}
\label{fig:system}
\vspace{-2mm}
\end{figure} 

\section{System Model}\label{sec:System}
As illustrated in Fig. \ref{fig:system}, we consider a grid-based urban network with $N$ intersections $\mathcal{I}$, where orthogonal roads of length $L$ support bi-directional traffic. We formulate the TSC and MEC models to enable the joint optimization of traffic flow and computational resource allocation.

\subsection{TSC Model}
Each intersection $i \in \mathcal{I}$ is controlled by a binary traffic signal $p_i(t) \in \{0, 1\}$ (0 for NS green, 1 for EW green). To ensure stability, phase switching $a^{tsc}_i(t)$ is constrained by a minimum duration $\tau_{min}$:
\begin{equation}
p_i(t+1) =
\begin{cases}
a^{tsc}_i(t), & \text{if } \tau_i(t) \ge \tau_{\min} \\
p_i(t), & \text{otherwise}
\end{cases}
\end{equation}

Vehicles arrive stochastically with target speeds $v_k^{target}$ and decelerate to a stop if the approaching signal is red. The primary TSC goal is to minimize the network-wide average waiting time. Let $\mathcal{K}$ be the set of vehicles and $W_k$ be the cumulative waiting time for vehicle $k$. The objective is formulated as:
\begin{equation}
\min_{\pi_{tsc}} J_{tsc} = \mathbb{E} \left[ \frac{1}{|\mathcal{K}|} \sum_{k \in \mathcal{K}} W_k \right].
\end{equation}

\subsection{MEC Offloading Model}
Each intersection hosts an MEC server of capacity $F_{mec}$ and range $R_{comm}$. Computation task $j$, characterized by a tuple $\langle D_j, \rho_j \rangle$ (data size and intensity), is generated via a density-dependent process. To minimize latency, the system selects an offloading mode $m \in \{loc, nei, veh, cld\}$ for each task.

\textit{Local Computing:} Processed at the current server $i$. Latency includes queuing $T_{j, i}^{wait}$ and execution:

\begin{equation}
T_{j}^{loc} = T_{j, i}^{wait} + \frac{D_j \rho_j}{F_{mec}}.
\end{equation}

\textit{Neighbor Offloading:} Forwarded via wired backhaul $R_{back}$ to an adjacent server $n$. Latency includes transmission, neighbor queuing $T_{j, n}^{wait}$, and execution:

\begin{equation}
T_{j}^{nei} = \frac{D_j}{R_{back}} + T_{j, n}^{wait} + \frac{D_j \rho_j}{F_{mec}}.
\end{equation}

\textit{Vehicular Offloading:} Offloaded via the wireless downlink $R_{down}$ to a vehicle $k$ with frequency $f_k$. The latency involves transmission and computation:

\begin{equation}
T_{j}^{veh} = \frac{D_j}{R_{down}} + \frac{D_j \rho_j}{f_k}.
\end{equation}

\textit{Cloud Offloading:} This mode serves as a fallback mechanism triggered when a vehicle exits the communication range before task completion (e.g., accelerating during a green phase), severing the V2I link. Consequently, the task is migrated to the remote cloud, incurring a fixed round-trip penalty $\tau_{cloud}$ added to the elapsed time $T_{elapsed}$:

\begin{equation}
T_{j}^{fail} = T_{elapsed} + \tau_{cloud}.
\end{equation}

Consequently, the MEC objective is to minimize the average latency for all tasks $\mathcal{J}$:

\begin{equation}
\min_{\pi_{off}} J_{offload} = \frac{1}{|\mathcal{J}|} \sum_{j \in \mathcal{J}} T_{j}^{mode},
\end{equation}
where $T_{j}^{mode}$ corresponds to the latency of the selected strategy.

\begin{figure*}[tb]
\vspace{-3mm}
\centering
\includegraphics[width=0.82\textwidth]{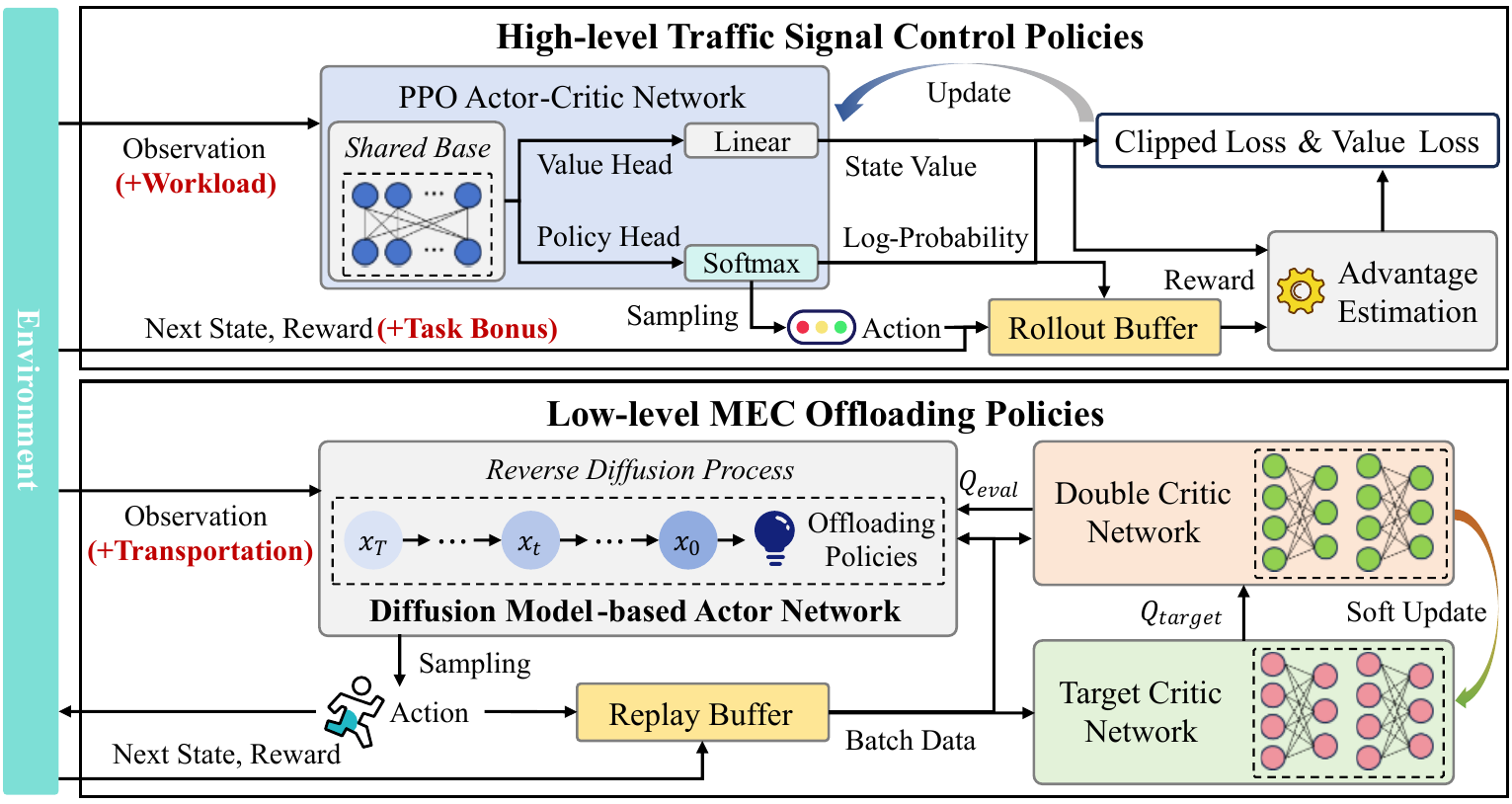}
\vspace{-3mm}
\caption{Overview of the JO-DHD framework, integrating the joint optimization mechanism with a diffusion-based DRL network. The upper module implements the traffic signal controller using an on-policy PPO algorithm to manage discrete traffic phases based on traffic and workload states. The lower module leverages a conditional reverse diffusion process, guided by observed transportation dynamics, to generate high-fidelity offloading actions, thereby enabling precise handling of complex vehicular computing environments.}
\label{fig:framework}
\vspace{-3mm}
\end{figure*}

\section{Methodology}
\label{Methodology}
In this section, we present the comprehensive design of the proposed JO-DHD framework, which orchestrates the synergistic operation of TSC and MEC offloading. As illustrated in Fig.~\ref{fig:framework}, the framework is structured to address the fundamental challenges of heterogeneous objective conflicts, partial environmental observability, and high-dimensional action spaces. The architecture consists of two core components: 1) The \textit{Joint Optimization Mechanism} that unifies the disparate dynamics of mobility and computation into a holistic control environment; 2) The \textit{Diffusion-based DRL Network} that utilizes the conditional generative diffusion model to explore optimal joint policies within a complex combinatorial action space. In the following subsections, we elaborate on these modules.

\subsection{Joint Optimization Mechanism}
The proposed mechanism unifies the disparate domains of physical traffic flow and digital task offloading into a holistic MDP. A fundamental challenge in this unification lies in the inherent conflict between the heterogeneous objectives: TSC typically prioritizes mobility efficiency by flushing vehicles through intersections, whereas MEC offloading often benefits from vehicle retention to foster ad hoc computing clusters. To resolve this contradiction, we model their interaction within a shared spatiotemporal environment, with decision-making at two distinct timescales. The TSC agent operates on a macro timescale (denoted by the step $t_h$) and dynamically adjusts signal phases to regulate the spatial distribution of vehicles. Conversely, the MEC offloading agent operates on a micro timescale (step $t_l$), scheduling tasks based on the instantaneous topology established by the traffic signals. This hierarchical structure enables the system to navigate trade-offs, strategically utilizing traffic congestion as a computational resource when necessary.

\subsubsection{Heterogeneous State Space Construction}
To support this coupled decision-making, we construct a heterogeneous state space that provides each agent with cross-domain awareness.
For the high-level TSC, the state $s_h$ is defined as a tuple $s_h = \{ \mathbf{q}, \mathbf{l}, \mathbf{r}, \mathbf{\psi} \}$.
Here, $\mathbf{q} = \{q^{NS}, q^{EW}\}$ denotes the traffic queue lengths in North-South and East-West directions.
Crucially, we introduce $\mathbf{l} = \{l^{NS}, l^{EW}\}$ to represent the computational load distribution, quantified by the aggregated size of pending tasks in each direction.
Additionally, $\mathbf{r} = \{r^{NS}, r^{EW}\}$ denotes the resource departure risk, which accounts for vehicles carrying unfinished tasks near the communication boundary.
$\mathbf{\psi} = \{p, \tau\}$ indicates the current phase index and elapsed duration.
This design empowers the agent to perceive 'digital congestion' alongside physical queues.
Simultaneously, for the low-level MEC offloading, the state $s_l$ is formulated as $s_l = \{ \mathbf{g}, \mathbf{\psi}, \mathcal{V} \}$.
$\mathbf{g}$ represents the global MEC status, including the local task queue length and the load status of neighboring servers.
$\mathbf{\psi}$ is the shared signal phase information, enabling the offloading policy to anticipate topology changes (e.g., green light expiration).
$\mathcal{V} = \{ \mathbf{v}_1, \dots, \mathbf{v}_K \}$ denotes the set of features for available vehicles, where each vector $\mathbf{v}_k = [d_k, v_k, f_k]$ includes distance, velocity, and computing capacity.

\subsubsection{Joint Action Space}
The joint action space is structured to facilitate the hierarchical coordination between mobility control and resource management.
For the high-level TSC, the action $a_h$ corresponds to the phase switch command $a^{tsc}_i(t)$ defined in the System Model.
We simplify this into a binary control variable that determines the active phase configuration $p_i(t+1) \in \{0, 1\}$ (i.e., prioritizing NS or EW flow).
This macro-level action directly manipulates the network's physical topology.
For the low-level MEC offloading, the action $\mathbf{a}_l$ constitutes a high-dimensional decision vector covering the Cloud-Edge-Terminal spectrum.
For each task $j \in \mathcal{J}$, the agent selects an optimal execution mode by setting the indicators $\{\mathbb{I}_j^{loc}, \mathbb{I}_j^{nei}, \mathbb{I}_j^{veh}, \mathbb{I}_j^{cld}\}$.
The critical design feature here is the explicit coupling between these two domains.
The traffic action $a_h$ serves as a topology shaper: by extending the dwell time (red light), it essentially freezes the mobile resources, transforming transient vehicles into stable edge computing nodes.
This mechanism allows the offloading agent to exploit vehicular resources ($\mathbb{I}_j^{veh}$) more aggressively.
Conversely, the offloading action $\mathbf{a}_l$ provides the flexibility to adapt to traffic mandates.
When $a_h$ enforces rapid vehicle passage (green light) to minimize delay, $\mathbf{a}_l$ offloads tasks to fixed edge servers or stability-guaranteed neighbor nodes, thereby maintaining service continuity despite the dynamic physical constraints.

\subsection{Diffusion-based DRL Network}

\begin{figure}[tb]
    \centering
    \vspace{2mm}
    \includegraphics[width=0.46\textwidth]{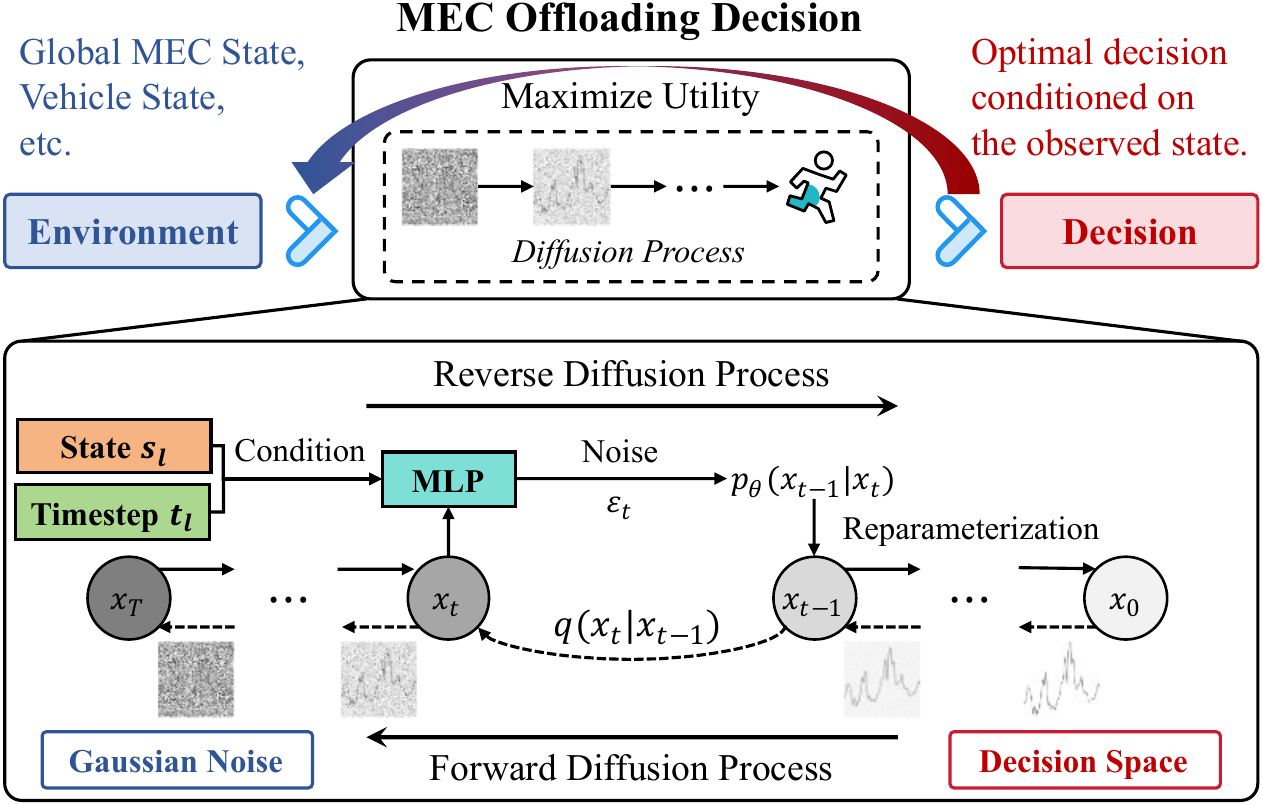}
    \caption{The neural network architecture of the conditional diffusion-based actor for MEC offloading. The model integrates state observations and diffusion timesteps as conditions to guide the reverse diffusion process via a deep MLP backbone, generating optimal offloading decisions bounded within the feasible action space.}
    \vspace{-5mm}
    \label{fig:d2sac}
\end{figure}

The combinatorial nature of joint traffic-offloading decisions yields a high-dimensional, discrete action space that overwhelms conventional DRL policies.
To address this, we propose a diffusion-based actor (illustrated in Fig.~\ref{fig:d2sac}) that fundamentally redefines the policy-generation paradigm.
Instead of predicting a static action distribution, we model the optimal policy as a conditional generative process.
By leveraging the probabilistic modeling power of diffusion models, the agent progressively denoises a random Gaussian variable into a precise joint action vector conditioned on the current state.
This formulation effectively converts the complex optimization problem into a manageable iterative denoising task, enabling the agent to explore and capture the multimodal distribution of optimal strategies within the vast combinatorial space.

\subsubsection{Conditional Reverse Diffusion Architecture}
The core function of the diffusion-based DRL policy is to robustly sample the MEC offloading action $a_l \sim \pi_{\psi}(\cdot|s_l)$ from a complex distribution. To achieve this, we harness the generative capability of diffusion models, which construct the target action by reversing a Gaussian noise injection process. Starting from a pure white noise sample $\mathbf{x}_T \sim \mathcal{N}(\mathbf{0}, \mathbf{I})$, the actor network iteratively removes noise over $T$ timesteps to recover the clean action $a_l$ (approximated as $\hat{\mathbf{x}}_0$). The reverse diffusion process is governed by the conditional transition distribution:
\begin{equation}
p_\theta(\mathbf{x}_{t-1} | \mathbf{x}_t, s_l) = \mathcal{N}(\mathbf{x}_{t-1}; \boldsymbol{\mu}_\theta(\mathbf{x}_t, t, s_l), \tilde{\beta}_t \mathbf{I}),
\end{equation}
where the mean $\boldsymbol{\mu}_\theta$ is parameterized by our neural network. Distinct from standard implementations that predict the noise residual $\bm{\epsilon}$, our architecture directly predicts the reconstructed action $\hat{a}_l$ \cite{wang2023diffusion}. This parameterization is crucial for our control task as it enforces the physical boundary constraints of the action space at every denoising step, improving sampling stability. The mean is then computed via the posterior formula:
\begin{equation}
\begin{split}
\boldsymbol{\mu}_\theta(\mathbf{x}_t, t, s_l) = & \frac{\beta_t \sqrt{\bar{\alpha}_{t-1}}}{1-\bar{\alpha}_t} \hat{a}_l(\mathbf{x}_t, t, s_l) \\
& + \frac{(1-\bar{\alpha}_{t-1})\sqrt{\alpha_t}}{1-\bar{\alpha}_t} \mathbf{x}_t.
\end{split}
\end{equation}

To accurately approximate the mapping $\hat{a}_l(\mathbf{x}_t, t, s_l)$, we implement a specialized neural network architecture designed for high-dimensional control, as visualized in Fig.~\ref{fig:d2sac}. The architecture integrates temporal context, state information, and noisy actions into a fused representation. Specifically, the diffusion timestep $t$, which indicates the noise intensity, is projected into a high-dimensional space using sinusoidal positional embeddings \cite{10555}. This mechanism preserves high-frequency temporal information, which is critical for distinguishing between noise levels. Simultaneously, the state $s_l$ is processed by a dedicated encoder to extract semantic features. These embeddings are concatenated with the noisy action $\mathbf{x}_t$ and fed into a deep Multi-Layer Perceptron (MLP) backbone. We adopt the \textit{Mish} activation function \cite{Misra2020MishAS}, defined as 
\begin{equation}
    f(x) = x \cdot \tanh(\ln(1 + e^x)), 
\end{equation}
throughout the hidden layers. Unlike the conventional ReLU, Mish offers a smooth, non-monotonic profile that facilitates better gradient flow during the deep recursive backpropagation required by diffusion models. Finally, the network output is passed through a tanh activation layer. This strictly bounds the predicted original action $\hat{a}_l$ within the feasible range $[-1, 1]$, ensuring that the generated offloading decisions inherently satisfy the physical constraints of the MEC system without requiring post-hoc clipping.

\subsubsection{Asynchronous Cooperative Training Framework}
To effectively orchestrate the joint optimization of TSC and MEC offloading, we propose an Asynchronous Hierarchical Coupled Training (AHCT) strategy. This framework addresses the challenge of coordinating two heterogeneous agents operating on distinct timescales: the TSC agent maximizes mobility efficiency at the macro-scale $t_h$, while the MEC agent optimizes computational throughput at the micro-scale $t_l$. The training process integrates PPO for signal control and diffusion-based SAC for task offloading, coupled through a shared environment and a composite reward mechanism.

To address the non-stationary dynamics of traffic flow and the computational demands, we employ Proximal Policy Optimization (PPO). We instantiate the traffic policy $\pi_{\theta}^{tsc}$ using a shared-parameter MLP architecture. This backbone maps the heterogeneous state $s_{t_h} = [\mathbf{q}, \mathbf{l}, \mathbf{r}, \mathbf{\psi}]$ into a unified latent embedding, which then bifurcates into two heads: an actor head outputting a categorical distribution over phase configurations $a_{t_h}$ via softmax normalization, and a critic head estimating the scalar state value $V(s_{t_h})$.

To reduce the variance of gradient estimates and effectively assign credit to macro-actions that yield delayed computational rewards (e.g., $N_{done}$), we utilize Generalized Advantage Estimation (GAE) to compute the advantage $\hat{A}_{t_h}$ \cite{DBLP:journals/corr/SchulmanMLJA15}. Finally, the network parameters $\theta$ are updated by maximizing the standard PPO clipped surrogate objective, augmented with a value-function-squared error term and an entropy bonus. This trust-region update mechanism prevents destructive policy changes, ensuring monotonic improvement and allowing the agent to stably converge towards a strategy that balances mobility efficiency with MEC resource availability.

To handle the high-dimensional action space of MEC offloading, inspired by~\cite{du2024diffusion}, we employ Diff-SAC, a hybrid algorithm that synergizes the sample efficiency of SAC with the expressiveness of diffusion models. Unlike standard SAC, which assumes a unimodal Gaussian policy, Diff-SAC models the policy as a conditional diffusion process, enabling the agent to capture complex, multimodal relations between traffic states and optimal offloading strategies.

For \textit{Policy Evaluation}, we employ a Double Critic architecture to mitigate value overestimation bias. We instantiate two parallel Q-networks, $Q_{\phi_1}$ and $Q_{\phi_2}$, parameterized by the proposed MLP-Mish backbone. Q-networks take the state-action pair $(s_l, a_l)$ as input and estimate the soft Q-value. Parameters are updated by minimizing the soft Bellman residual:
\begin{equation}
L(\phi_i) = \mathbb{E}_{(s_l, a_l, R_l, s_l') \sim \mathcal{D}_{mec}} \left[ \left( Q_{\phi_i}(s_l, a_l) - y \right)^2 \right],
\end{equation}
where $y$ is the target value computed by incorporating the entropy bonus:
\begin{equation}
\begin{split}
y = R_l + \gamma \bigg( & \min_{j=1,2} Q_{\phi_j'}(s_l', a_l') \\
& - \alpha \log \pi_{\psi}(a_l'|s_l') \bigg).
\end{split}
\end{equation}
$a_l'$ is the next action sampled from the current policy, and $\alpha$ is the temperature parameter automatically tuned to maintain a target entropy.

For policy improvement, we update the diffusion-based actor $\pi_{\psi}$ to maximize the expected Q-value and entropy. A key challenge in diffusion RL is that the exact log-likelihood $\log \pi_{\psi}(a_l|s_l)$ is intractable due to the iterative sampling chain. To resolve this, we approximate the policy log-probability using the distribution of the final denoising step. As derived from the reverse process, the final transition is Gaussian. By applying the reparameterization trick, we construct a differentiable computational graph that propagates gradients from the critic networks back through the diffusion chain to the actor. The policy loss is formulated as:
\begin{equation}
\begin{split}
J(\psi) = \mathbb{E}_{s_l \sim \mathcal{D}_{mec}, \mathbf{\epsilon} \sim \mathcal{N}} \bigg[ & \alpha \log \pi_{\psi}(\hat{a}_l|s_l) \\
& - \min_{j=1,2} Q_{\phi_j}(s_l, \hat{a}_l) \bigg],
\end{split}
\end{equation}
where $\hat{a}_l = f_\psi(s_l, \mathbf{\epsilon})$ represents the action generated by the reparameterized diffusion sampler. This optimization drives the diffusion model to generate offloading actions that yield high long-term returns while maintaining stochastic diversity.

The effective coordination of TSC and MEC offloading necessitates a training framework that accommodates their inherent temporal heterogeneity. We propose an AHCT strategy, which orchestrates the PPO-based mobility manager and the Diff-SAC-based resource scheduler across distinct timescales.

The system dynamics evolve over two disparate timescales: the \textit{macro-step} $t_h$ for traffic signal switching and the \textit{micro-step} $t_l$ for task offloading. We define the temporal abstraction ratio as $K = \tau_{min} / \Delta t_l$, implying that one macro-action $a_h$, decided at time $t_h$, persists for at least $K$ micro-steps. During this retention period, the physical topology remains relatively static (phase locked), while the computational demand fluctuates rapidly. Consequently, the traffic agent perceives the environment as a Semi-Markov Decision Process (SMDP), operating at the coarse granularity of $t_h$, while the offloading agent operates within a standard MDP at the fine granularity of $t_l$, conditioned on the current phase.

The interaction follows a nested loop structure. At the beginning of a macro-step $t_h$, the TSC agent observes $s_h$ and selects a phase configuration $a_h$. This action shapes the environment for a sequence of micro-steps $t_l \in [t_h, t_h + K \cdot \Delta t_l)$. Inside this window, the MEC agent iteratively observes $s_l(t_l)$, executes $a_l(t_l)$, and stores the transition $(s_l, a_l, R_l, s_l')$ into the local replay buffer $\mathcal{D}_{mec}$. Crucially, the TSC agent's reward is not immediate. It aggregates the performance feedback over the entire retention period:
\begin{equation}
R_h^{agg}(t_h) = \sum_{k=0}^{K-1} \gamma^{k} R_h(t_h + k \cdot \Delta t_l),
\end{equation}
where $R_h(\cdot)$ reflects the instantaneous traffic flow and task completion updates. This aggregated transition $(s_h, a_h, R_h^{agg}, s_h')$ is stored in the macro-buffer $\mathcal{D}_{tsc}$ only after the phase switch concludes.

Reflecting the asynchronous interaction, the optimization processes are also decoupled. The Diff-SAC agent updates its parameters $\psi, \phi$ frequently at every micro-step $t_l$ to adapt to the fast-changing task request patterns. In contrast, the PPO agent updates via trajectory segments collected in $\mathcal{D}_{tsc}$ only after a complete episode or a fixed batch of macro-steps. This frequency mismatch prevents the non-stationarity of the low-level policy from destabilizing the high-level learning. 

\section{Evaluation}\label{sec:Evaluation}

\subsection{Experimental Setup}

We evaluate the proposed JO-DHD framework using a high-fidelity integrated simulation platform that combines microscopic traffic flow logic with edge computing dynamics. The traffic network is modeled as a $2 \times 2$ grid topology comprising four interconnected intersections, spanning an area of $400 \times 400$ meters. Each road segment is $200$ meters long and supports bi-directional traffic. To simulate realistic urban mobility patterns, we define fixed routing trajectories covering all intersections. Vehicle arrival follows a dynamic process where inter-arrival times are sampled from a uniform distribution $U(4.8, 7.2)$ seconds under normal conditions, with specific peak intervals ($1000s < t < 2000s$) having higher density (arrival interval $\approx 2.4s$) to test system robustness under congestion. The simulation uses a fine-grained physical time step of $\Delta t = 0.1 s$. The control hierarchy is synchronized as follows: the MEC offloading agent makes decisions at every micro-step $t_l$ ($1.0s$), while the TSC agent updates signal phases at every macro-step $t_h$ ($2.0s$), subject to the minimum green time ($12.0s$) constraint used in the System Model.

Regarding the computational environment, we deploy an MEC server at each intersection, equipped with a processor capacity of $F_{mec} = 4.0$ GHz. The servers are interconnected via high-speed backhaul links with a transmission rate of $R_{back}=100$ Mbps. To model the heterogeneity of vehicular resources, the ground-truth computing capacity of vehicles is modeled as a truncated Gaussian distribution ranging from $1.2$ GHz to $1.8$ GHz, reflecting diverse device capabilities. Computational tasks are generated based on the spatiotemporal Poisson process defined in Sec.~\ref{sec:System}, parametrized by a task generation coefficient $\alpha=0.35$ tasks/sec/vehicle and a background traffic factor of $\beta=0.2$. Task data sizes $D_j$ are uniformly distributed between $[1, 3]$ Mbits, with a computational intensity of $\rho_j = 1000$ cycles/bit. If a vehicle carrying an incomplete task departs the communication range ($R_{comm}=100m$), the task is considered failed and incurs a cloud penalty delay of $\tau_{cloud}=5.0s$.

\subsection{Baselines \& Metrics}

We compare JO-DHD against four representative DRL baselines. To ensure a fair comparison and isolate the benefits of joint optimization, the baselines operate under decoupled control: TSC is governed by fixed rule-based strategies, while computational offloading is optimized by the respective DRL agents. The fixed TSC strategies include: 1) \textbf{Fixed-12s}: A symmetric pre-timed cycle with 12s green time per phase; 2) \textbf{Fixed-24s}: A longer symmetric cycle with 24s green time; 3) \textbf{Main-Priority}: An asymmetric strategy allocating 24s to North-South and 12s to East-West directions, favoring main road throughput.

\textbf{PPO \cite{schulman2017proximal}:} PPO is a classic on-policy actor-critic algorithm that employs a stochastic policy by parameterizing the mean and standard deviation of a Gaussian distribution. It optimizes continuous offloading decisions via a clipped surrogate objective, ensuring stable policy updates within a trust region.

\textbf{DDPG \cite{lillicrap2019continuouscontroldeepreinforcement}:} DDPG serves as an off-policy actor-critic baseline utilizing standard MLPs with ReLU activations, where the actor generates deterministic offloading decisions via a scaled hyperbolic tangent mapping. To mitigate early-stage instability, the algorithm includes a warm-up phase with random action sampling to populate the replay buffer before gradient updates.

\textbf{D2TD3 \cite{sun2025generative}:} D2TD3 is a generative reinforcement learning algorithm that integrates a conditional reverse diffusion process as the policy network within the TD3 architecture. By progressively refining Gaussian noise into continuous actions via a denoising chain and employing twin critic networks, it effectively captures complex data distributions, thereby enhancing exploration and decision stability.

\textbf{TMARL \cite{chen2024transformer}:} TMARL is a scalable multi-agent reinforcement learning framework that utilizes a Transformer encoder with parameter sharing to process dynamic, variable-length environmental states. By leveraging self-attention mechanisms, it effectively aggregates critical global features to support continuous decision-making across changing network topologies.

For performance evaluation, we utilize two primary metrics: \textbf{Average Vehicle Waiting Time ($W$)} and \textbf{Average Task Offloading Latency ($L$)}. To provide a holistic assessment of joint optimization, we define a composite score metric that quantifies the relative improvement over a reference baseline (the second-best-performing method, denoted Base). The score is calculated as:
\begin{equation}
Score = 100 \times \left( 1 + \alpha \frac{W_{base} - W}{W_{base}} + \beta \frac{L_{base} - L}{L_{base}} \right),
\end{equation}
where $\alpha$ and $\beta$ are weighting coefficients balancing the contribution of mobility and computation improvements, set to $\alpha=0.5$ and $\beta=0.5$ in our experiments. This metric normalizes the performance gains, providing a unified view of system efficiency.

\begin{table}[t]
\centering
\caption{Performance Comparison with Baselines}
\label{tab:comparison}
\vspace{-2mm}
\renewcommand{\arraystretch}{1.2}
\begin{tabular}{c c c c c}
\toprule
\textbf{Algorithm} & \textbf{TSC Strategy} & \textbf{$W$ (s)} & \textbf{$L$ (s)} & \textbf{Score} \\
\midrule
\multirow{3}{*}{PPO} 
    & Fixed-12s & 8.52 & 116.70 & 85.62 \\
    & Fixed-24s & 12.71 & 263.64 & -20.02 \\
    & Main-Priority & 13.51 & 153.80 & 35.87 \\
\midrule
\multirow{3}{*}{DDPG} 
    & Fixed-12s & 8.52 & 231.41 & 22.35 \\
    & Fixed-24s & 12.71 & 187.44 & 22.01 \\
    & Main-Priority & 13.51 & 106.48 & 61.98 \\
\midrule
\multirow{3}{*}{TMARL} 
    & Fixed-12s & 8.52 & 250.19 & 11.99 \\
    & Fixed-24s & 12.71 & 66.47 & 88.74 \\
    & Main-Priority & 13.51 & 123.02 & 52.85 \\
\midrule
\multirow{3}{*}{D2TD3} 
    & Fixed-12s (Base) & \textbf{8.52} & \textbf{90.64} & \textbf{100.00} \\
    & Fixed-24s & 12.71 & 73.51 & 84.86 \\
    & Main-Priority & 13.51 & 104.63 & 63.00 \\
\midrule
\textbf{JO-DHD} & \textbf{Joint Opt.} & 8.69 & \textbf{71.07} & \textbf{109.80} \\
\midrule
\textbf{Improvement} & -- & -- & -- & \textbf{+9.8\%} \\
\bottomrule
\vspace{-5mm}
\end{tabular}
\end{table}

\subsection{Performance Evaluation}

In this section, we present a comprehensive evaluation to validate the effectiveness of our proposed JO-DHD framework. Table~\ref{tab:comparison} summarizes the quantitative performance of the proposed JO-DHD against four baselines under different TSC strategies. JO-DHD achieves the highest overall score of 109.80, outperforming the best baseline (D2TD3 with Fixed-12s) by 9.8\%. Traditional DRL algorithms (PPO, DDPG) and TMARL are highly sensitive to the pre-set TSC strategies. For instance, while Fixed-12s reduces vehicle waiting time, it severely degrades offloading latency due to insufficient dwell time for task transmission. Conversely, Main-Priority improves connectivity but causes excessive traffic congestion. This volatility confirms that static TSC creates a bottleneck for MEC performance. Although the baseline D2TD3 (Fixed-12s) achieves a competitive score of 100.00 due to its generative capability, it lacks control over the physical environment. In contrast, JO-DHD dynamically coordinates signal phases. Notably, JO-DHD yields a waiting time marginally higher than the theoretical minimum, yet this negligible traffic cost results in a dramatic reduction in offloading latency. This result validates our core motivation: the agent intelligently retains vehicles at intersections to form stable `computing clusters', thereby maximizing the utility of onboard resources without significantly disrupting traffic flow.

\begin{table}[t]
\centering
\caption{Ablation Study of JO-DHD Components}
\label{tab:ablation}
\renewcommand{\arraystretch}{1.2} 
\begin{tabular}{ccccc} 
\toprule
\textbf{Algorithm} & \textbf{TSC Strategy} & \textbf{$W$ (s)} & \textbf{$L$ (s)} & \textbf{Score} \\
\midrule
Ours w/o Diffusion & Joint Opt. & 8.69 & 101.69 & 92.97 \\
\midrule
\multirow{3}{*}{Ours w/o TSC} 
    & Fixed-12s & 8.52 & 91.85 & 99.33 \\
    & Fixed-24s & 12.71 & 108.17 & 65.69 \\
    & Main-Priority & 13.49 & 126.09 & 51.28 \\
\midrule
\textbf{JO-DHD} & \textbf{Joint Opt.} & \textbf{8.69} & \textbf{71.07} & \textbf{109.80} \\
\bottomrule
\end{tabular}
\vspace{-2mm}
\end{table}

\begin{figure}[t]
\centering
\vspace{-2mm}
\includegraphics[width=0.96\linewidth]{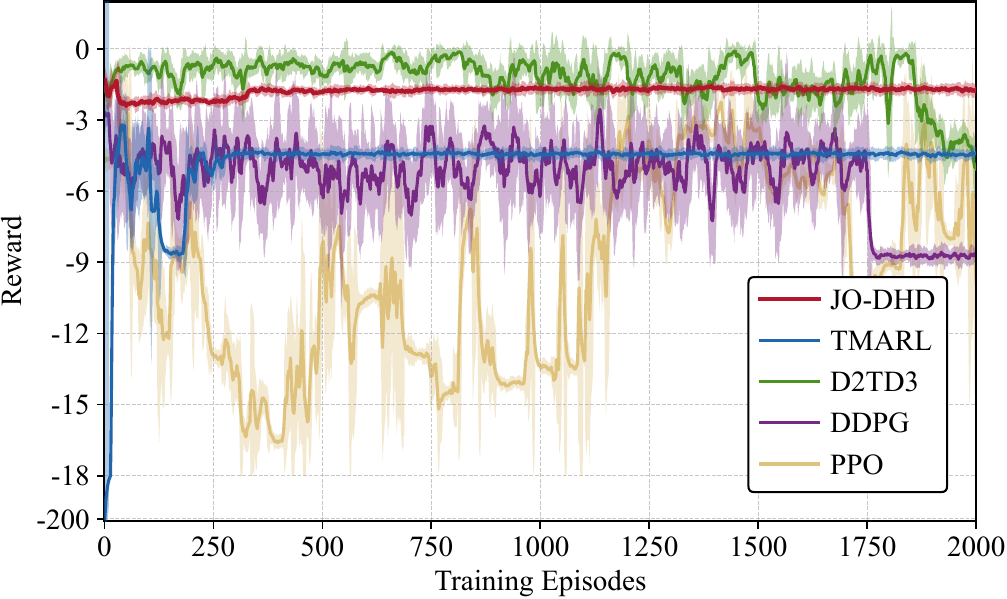}
\vspace{-2mm}
\caption{Convergence comparison of cumulative rewards during the training process.}
\vspace{-3mm}
\label{fig:convergence}
\end{figure}

\begin{figure}[t]
\centering
\vspace{-2mm}
\includegraphics[width=0.95\linewidth]{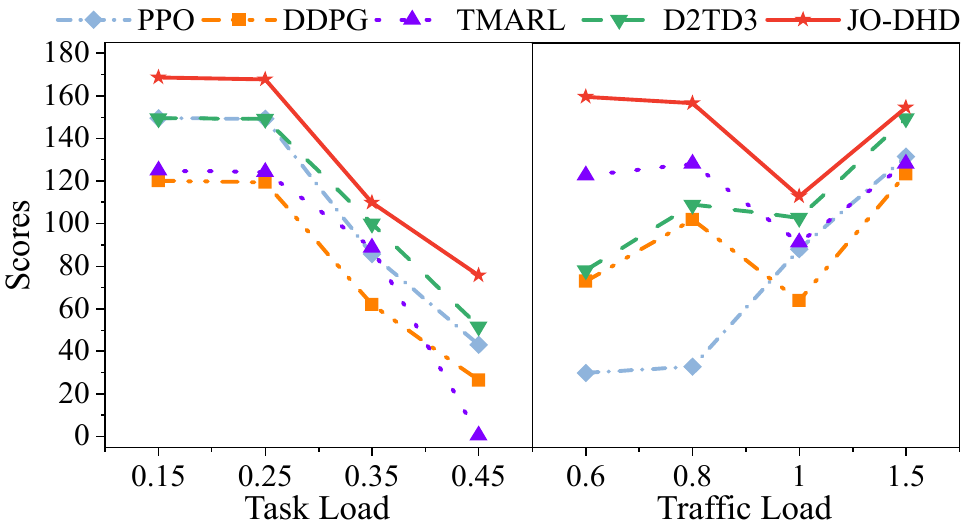}
\vspace{-2mm}
\caption{Performance robustness against varying environmental dynamics: impact of task generation load, and impact of traffic density.}
\vspace{-2mm}
\label{fig:load}
\end{figure}

To further verify the effectiveness of the specific components within JO-DHD, we conducted an ablation study as shown in Table~\ref{tab:ablation}. We compared the full JO-DHD model against two variants: \textit{Ours w/o Diffusion} (replacing the diffusion policy with a standard deterministic policy) and \textit{Ours w/o TSC} (disabling the signal control module and using fixed presets). Removing the diffusion module results in performance degradation, with the score dropping to 92.97 and latency increasing to 101.69s. This indicates that standard deterministic policies struggle to explore the high-dimensional action space of joint offloading and signal control. The diffusion mechanism effectively enhances policy expressiveness, enabling the agent to find fine-grained solutions that standard actors miss.  The w/o TSC variants exhibit significant instability across different presets, with scores ranging from 51.28 to 99.33. Even the best fixed strategy (Fixed-12s) fails to match the performance of the joint optimization. This confirms that TSC is not merely an environmental factor but an active decision variable. By coupling TSC with MEC, the proposed JO-DHD adapts the physical network topology to digital service demands, achieving an optimal state that decoupled methods cannot reach.

Fig.~\ref{fig:convergence} compares the cumulative reward convergence of JO-DHD against state-of-the-art baselines. JO-DHD achieves the highest asymptotic reward with rapid convergence (approx. 300 episodes) and minimal variance, demonstrating the effectiveness of the proposed hierarchical diffusion framework. Although the generative-based D2TD3 attains similar peak performance, it exhibits high instability and catastrophic forgetting (e.g., near Episode 1750), highlighting the necessity of our joint optimization approach. Meanwhile, TMARL converges stably but stagnates at a sub-optimal value, indicating insufficient exploration capability in high-dimensional spaces. Finally, standard baselines like DDPG and PPO fail to learn effective policies, suffering from significant fluctuations and low rewards.

\begin{figure}[tb]
\centering
\includegraphics[width=0.92\linewidth]{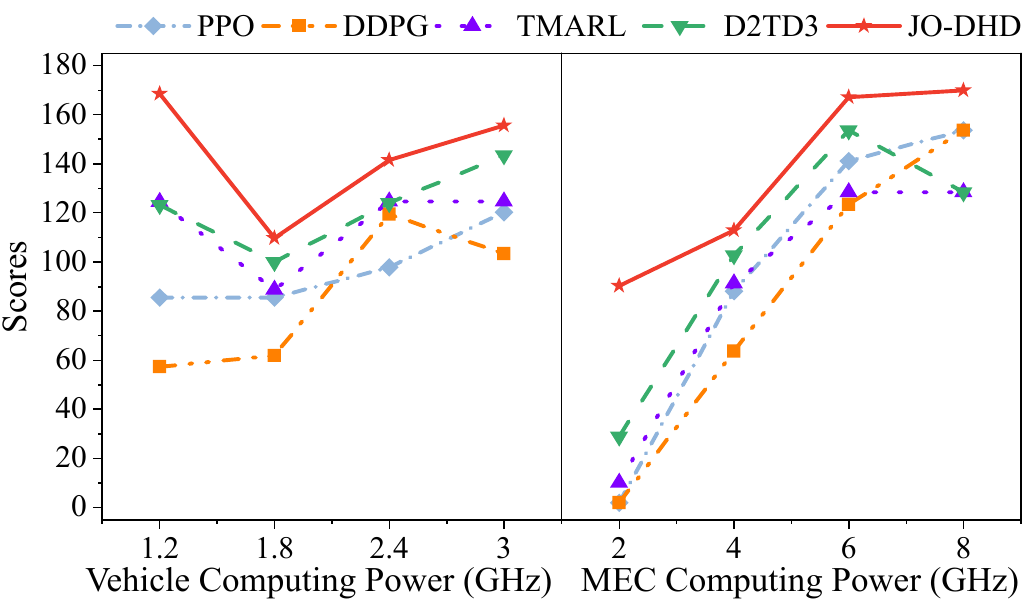}
\vspace{-2mm}
\caption{Impact of computational resource capacity on system utility: vehicular computing capability, and MEC server frequency.}
\vspace{-2mm}
\label{fig:cpu}
\end{figure}

\begin{figure}[tb]
\centering
\includegraphics[width=0.9\linewidth]{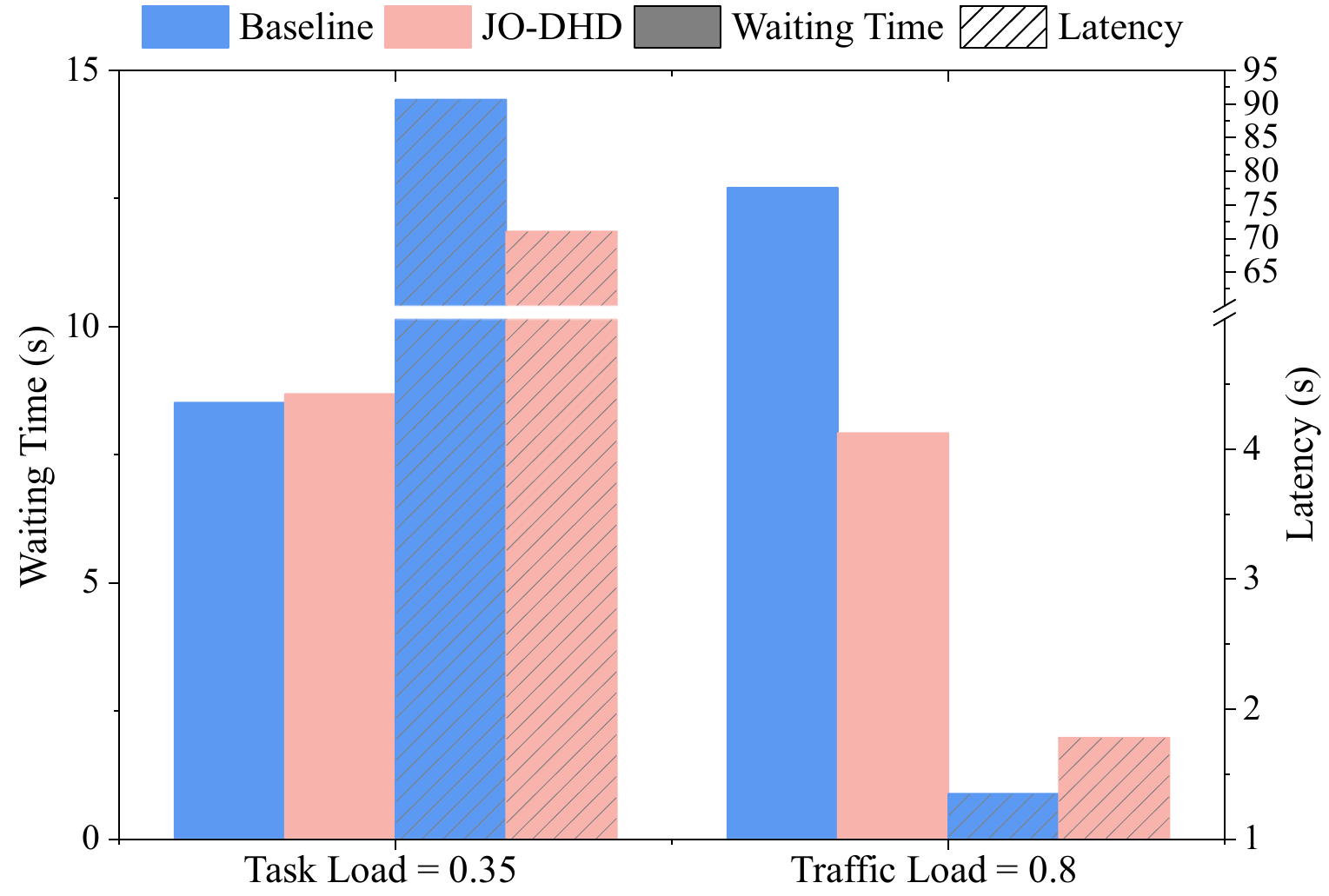}
\vspace{-2mm}
\caption{Micro-level trade-off analysis between TSC (Waiting Time) and MEC (Offloading Latency). The comparison highlights how JO-DHD dynamically sacrifices the non-critical metric to alleviate the system bottleneck under computation-intensive (left) and traffic-intensive (right) scenarios.}
\vspace{-2mm}
\label{fig:balance}
\end{figure}

To evaluate the robustness and scalability of JO-DHD, we analyze the impact of key environmental parameters (task load, traffic density) and resource capacities (vehicular and MEC computing power) on the system score. Fig.~\ref{fig:load} illustrates the system performance under varying environmental pressures. Regarding the Task Generation Load (left plot), as the computational demand intensifies from 0.15 to 0.45, the performance of all algorithms naturally degrades due to increased queuing latency and resource contention. However, JO-DHD exhibits superior robustness, maintaining a high score (0.45) even under heavy loads, whereas baselines such as TMARL and PPO suffer a sharp performance collapse. This suggests that our diffusion-based policy effectively identifies offloading opportunities in resource-constrained scenarios. Concerning Traffic Density (right plot), a non-monotonic trend is observed. Notably, when the traffic load increases from 1.0 to 1.5, the scores of traditional baselines (e.g., DDPG) deteriorate due to severe congestion. In contrast, JO-DHD and D2TD3 demonstrate a performance rebound. This phenomenon validates the core premise of our joint optimization: high traffic density, while challenging for transport, provides a rich pool of vehicular computing resources. JO-DHD actively orchestrates signal phases to retain these resources, effectively converting the `traffic burden' into a `computing asset'.

Fig.~\ref{fig:cpu} investigates the system's sensitivity to hardware capabilities.
In terms of Vehicular Computing Capability (left plot), increasing the computing power generally improves the system score. JO-DHD consistently outperforms the baselines, indicating its ability to optimally match delay-sensitive tasks with high-performance vehicles through precise vehicular offloading decisions.
With respect to MEC Server Frequency (right plot), as the MEC capacity expands from 2 GHz to 8 GHz, the system score rises significantly. JO-DHD achieves the fastest performance saturation, reaching a high utility plateau earlier than TMARL or PPO. This indicates that our algorithm is highly efficient at leveraging infrastructure upgrades, minimizing the need for overprovisioning hardware resources.

\begin{figure}[tb]
\centering
\includegraphics[width=\linewidth]{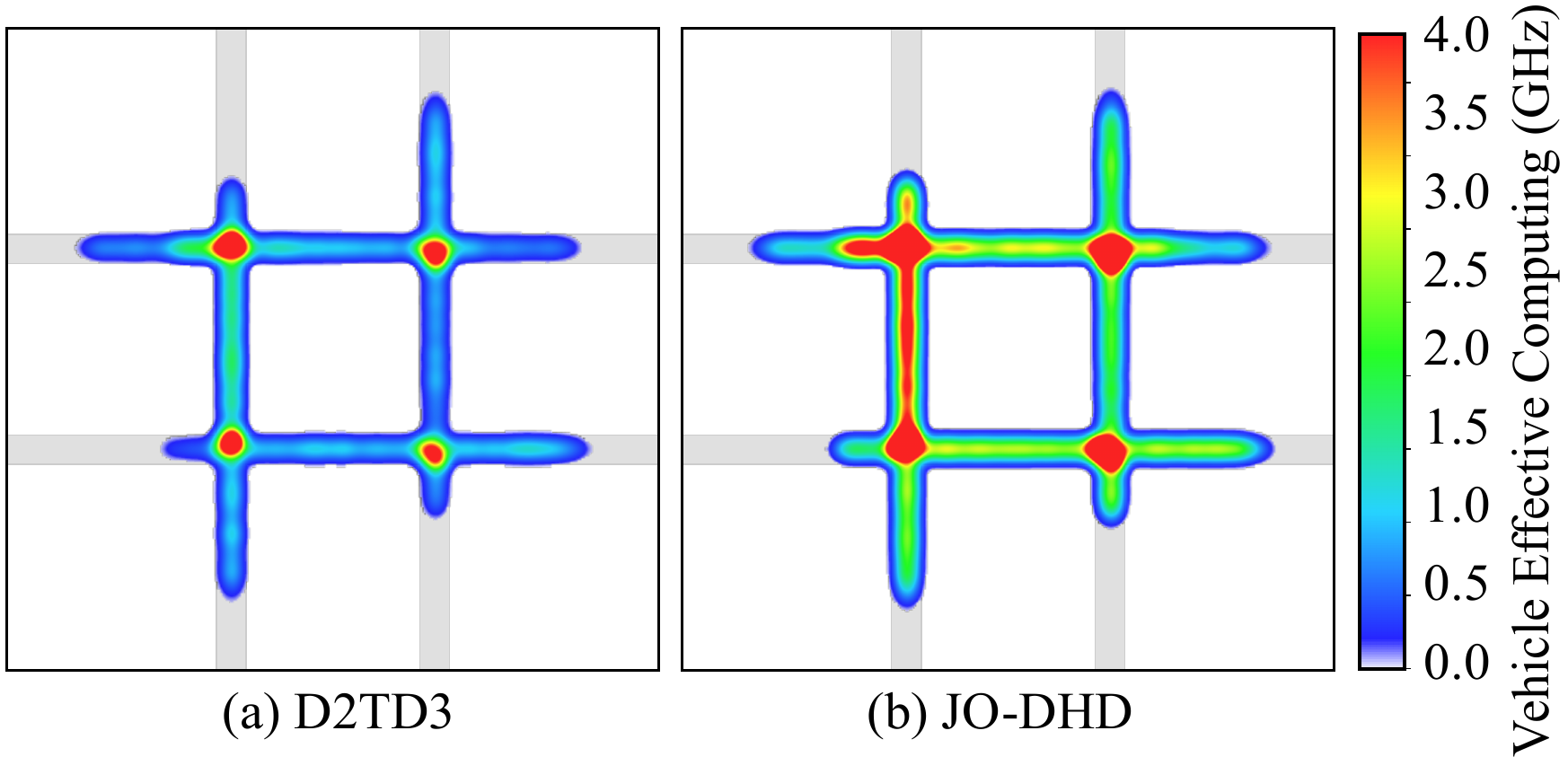}
\caption{Visualization of the spatial distribution of effective computing capacity within the road network. Compared to the optimal baseline D2TD3 (a), the proposed JO-DHD (b) significantly intensifies computing hotspots at intersections by coordinating traffic signals to retain high-performance vehicles, thereby forming robust local computing clusters.}
\label{fig:heatmap}
\end{figure}

To uncover the internal trade-off mechanism, we decomposed the aggregate score into the intuitive metrics of average waiting time and offloading latency, and evaluated them under distinct stress scenarios (see Fig.~\ref{fig:balance}). In the computation-intensive scenario (Task Load = 0.35), JO-DHD strategically sacrifices a marginal amount of traffic efficiency to achieve a substantial reduction in offloading latency. Conversely, in the traffic-intensive scenario (Traffic Load = 0.8), the agent identifies traffic flow as the bottleneck and shifts to a traffic-prioritized strategy, significantly minimizing waiting time to prevent congestion spillover while accepting a minor compromise in offloading performance. This adaptive behavior validates that JO-DHD acts as a dynamic arbiter, flexibly sacrificing non-critical metrics to maximize global utility.

To intuitively verify the formation of localized computing resources, we visualized the spatial distribution of effective computing capacity—defined as the aggregate vehicular computing power successfully utilized for task offloading—as shown in Fig.~\ref{fig:heatmap}.
In the baseline scenario (Fig.~\ref{fig:heatmap} (a)), although D2TD3 possesses a strong generative policy for offloading, the computing hotspots at intersections are relatively sparse and moderate (indicated by cooler colors). This is because, under fixed traffic signals, vehicles traverse the intersection rapidly, resulting in insufficient dwell time to establish stable vehicular offloading links for computation. Vehicles carrying potential computing resources leave the intersection before they can be effectively utilized.
In sharp contrast, JO-DHD (Fig.~\ref{fig:heatmap} (b)) exhibits prominent, high-intensity hotspots (deep red zones) precisely at the intersections. This visualization provides intuitive evidence that our joint optimization agent actively modulates signal phases to retain vehicles, effectively converting transient traffic flows into stable 'computing clusters'. By extending the service duration of vehicular nodes, JO-DHD ensures that a significantly higher proportion of onboard computing power is translated into effective computing power, thereby maximizing the utility of the edge infrastructure.

\section{Related Work} 
\label{RelatedWork}

\subsection{MEC Offloading}
The optimization of MEC in vehicular networks has been extensively studied, predominantly focusing on offloading decision-making under static or passively observed environments. With the continuous evolution of deep learning, DRL approaches, particularly those based on SAC and PPO, have become the standard for handling dynamic workloads and ensuring task deadlines \cite{liang2024lyapunov, uddin2025adaptive}. For instance, Tang \textit{et al.}~\cite{tang2025deep} proposed a collaborative DRL framework to coordinate task migration and resource allocation in distributed vehicular edge computing. While effective, these methods generally treat vehicle mobility as an unchangeable environmental constraint, optimizing only the digital transmission parameters.

\subsection{DRL for Network Optimization}
DRL has been widely used for optimizing complex decision-making processes in dynamic network environments~\cite{liu2024digital, liu2026joint, su2025jointly, liu2024coverage}. For instance, recent advancements have used transformer-based architectures to successfully address scalability challenges in multi-agent coordination and coverage tasks \cite{chen2024transformer}. Despite these successes, traditional DRL agents relying on simple Gaussian policies often struggle with the curse of dimensionality, leading to suboptimal performance in the multimodal joint action space of coupled traffic-computing networks \cite{11047530}. To address these limitations, we propose the JO-DHD framework, which leverages a conditional diffusion model to enhance policy expressiveness for precise, hierarchical network optimization.

\section{Conclusion}
This paper presents JO-DHD, a hierarchical framework for the joint optimization of MEC offloading and TSC in vehicular networks. By reinterpreting traffic congestion as a latent computational resource, we established a mechanism that actively coordinates signal phases to retain vehicles, thereby forming stable computing clusters. To address the complexity of the resulting high-dimensional joint action space, we utilized the conditional diffusion model to generate precise control policies. Experimental results confirm that JO-DHD effectively balances mobility efficiency and computational throughput, validating the feasibility of converting heavy traffic flows into usable edge computing power. Future work will focus on scaling this approach to city-level networks, exploring decentralized graph-based architectures to handle global spatial dependencies across large-scale infrastructure.

\bibliographystyle{IEEEtran}
\bibliography{references}
\end{document}